\documentclass[aps,prl,reprint,superscriptaddress]{revtex4-2}

\usepackage{amsmath,amssymb}
\usepackage{amsthm}
\usepackage{graphicx}
\usepackage{bm}
\usepackage{xcolor}
\usepackage{tikz}
\usetikzlibrary{arrows.meta,decorations.markings,shapes.geometric}
\usepackage[hidelinks]{hyperref}
\usepackage{physics}
\newtheorem{theorem}{Theorem}
\newtheorem{corollary}{Corollary}

\theoremstyle{remark}

\begin{document}

\title{Generalized Lieb-Schultz-Mattis theorem in one-dimensional aperiodic systems}
\author{Peiyao Liu}
\affiliation{Beijing National Laboratory for Condensed Matter Physics, Institute of Physics, Chinese Academy of Sciences, Beijing 100190, China}
\affiliation{School of Physical Sciences, University of Chinese Academy of Sciences, Beijing 101408, China}
\author{Yixin Ma}
\affiliation{Beijing National Laboratory for Condensed Matter Physics, Institute of Physics, Chinese Academy of Sciences, Beijing 100190, China}
\author{Xiao-Qi Sun}\email{xqsun@iphy.ac.cn}
\affiliation{Beijing National Laboratory for Condensed Matter Physics, Institute of Physics, Chinese Academy of Sciences, Beijing 100190, China}
\begin{abstract}
In the presence of translation and $U(1)$ symmetries, the Lieb-Schultz-Mattis (LSM) theorem forces a trivially gapped ground state to exhibit an integer filling per unit cell. This provides a fundamental constraint on insulators. Weak pattern equivariance is a natural generalization of translation invariance to aperiodic systems. Here we extend this concept to quantum states and prove an LSM theorem for one-dimensional aperiodic systems. We show the asymptotic quantization of the charge expectation value between recurrent patterns in general one-dimensional tilings, including one-dimensional quasicrystals, for a weakly pattern equivariant gapped ground state. Such a phenomenon can be observed on experimental platforms, e.g., Rydberg atom arrays.
\end{abstract}
\maketitle

\setlength{\abovedisplayskip}{7pt plus 2pt minus 3pt}
\setlength{\belowdisplayskip}{7pt plus 2pt minus 3pt}
\setlength{\belowdisplayshortskip}{4pt plus 2pt minus 2pt}

\setcounter{secnumdepth}{2}

\emph{Introduction.--}\label{sec:Intro}
One of the early triumphs of quantum mechanics was the explanation of metallic and insulating behavior in solids. Central to this understanding is the notion of electron filling, defined as the expectation value of electron occupation per unit cell. According to band theory, an insulator is possible only at integer filling. Remarkably, this simple rule survives even in the presence of strong interactions. In a charge-conserving system, a fully gapped insulator without spontaneous symmetry breaking or intrinsic topological order must have an integer filling. This fundamental constraint is a consequence of the Lieb–Schultz–Mattis (LSM) theorem, originally established for one-dimensional quantum spin chains, and its subsequent generalizations~\cite{Lieb_1961,Oshikawa_1997,Oshikawa_2000,Hastings_2005,Zaletel_2015,Cheng_2016,Cho_2017,Tasaki_2018,Else_2020,Ogata_2021,tasaki2022liebschultzmattistheoremtopologicalpoint}. Underlying this counting rule is the crucial assumption that the system has translation symmetry and possesses a unit cell. However, there exist a variety of phases in nature that lack translation symmetry and still exhibit
spatial order. Among those, quasicrystals are a prominent example~\cite{Shechtman_1984}. 
How should we understand the distinction between metals and insulators from the filling of charges in these systems? For noninteracting cases, the celebrated gap-labeling theorem~\cite{BELLISSARD_1992,bellissard2001spacestilingsfinitetelescopic} constrains the allowed average particle densities when the system is gapped. Nevertheless, the understanding of general interacting systems remains lacking.

Even in the absence of translation symmetry, identical local patterns can recur throughout an aperiodic tiling. The mathematical theory of (weak) pattern equivariance provides a framework for describing how functions inherit this recurrence~\cite{Kellendonk_2008,Kellendonk_2017}. A function is \emph{weakly pattern equivariant} (WPE) if its value at any position can be determined to arbitrary accuracy by a sufficiently large surrounding patch. In this Letter, we define WPE of quantum many-body states on tilings, which reduces to translation symmetry in the periodic case. This allows us to extend the LSM theorem to aperiodic systems. In particular, we proved that for a $U(1)$-symmetric Hamiltonian with a WPE, locally unique and gapped ground state, the expectation value of charge occupation between two sites surrounded by sufficiently large matching patterns must be close to an integer. The predicted filling constraint can be observed on existing experimental platforms.
We further illustrate our results numerically on a spin-$\frac{1}{2}$ long-range XY model under an external magnetic field, realizable by Rydberg atom~\cite{Chen_2023}. 

%\cite{Affleck_1986,SupplementalMaterial,Oshikawa_1997,Watanabe_2017,Tasaki_2026,Tasaki_2018,Emperauger_2025,Kellendonk_2017,Else_2020,Moon_2019,Shechtman_1984,deBruijn_1986}

\emph{Physical setup.--}\label{sec:LSM_trans}
We follow the infinite-chain formulation of the $U(1)$ LSM theorem in Refs.~\cite{Tasaki_2018, tasaki2022liebschultzmattistheoremtopologicalpoint}. Consider a $U(1)$-symmetric Hamiltonian $\hat H$ with uniformly bounded finite-range interactions. A ground state $\omega$ is described by a linear map
that assigns to each local operator $\hat A$ its expectation
value $\omega(\hat A)\equiv\langle\hat A\rangle_\omega$ \cite{tasaki2022liebschultzmattistheoremtopologicalpoint}. 
We require $\omega$ to be locally unique and gapped, with a $\gamma>0$ such that, for every local operator $\hat V$ satisfying $\langle\hat V\rangle_{\omega}=0$,
\begin{equation}\label{eq:ground-state-gap}
\langle\hat V^\dagger[\hat H,\hat V]\rangle_\omega
\ge \gamma \langle\hat V^\dagger\hat V\rangle_\omega.
\end{equation}
Physically, this condition means that all locally accessible states orthogonal to the ground state have an energy gap. It allows for ground-state degeneracy associated with spontaneous symmetry breaking, since distinct symmetry-broken ground states cannot be connected by local operators.

\begin{figure}[htbp]
\centering
\includegraphics[width=\columnwidth]{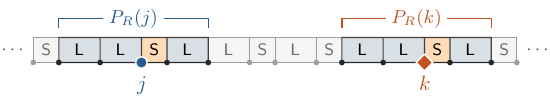}
\caption{Illustration of recurrent patches in the Fibonacci tiling. The sequence of long ($\mathsf{L}$) and short ($\mathsf{S}$) tiles is generated
by iterating the substitution rules $\mathsf{L}\mapsto \mathsf{LS}$ and
$\mathsf{S}\mapsto \mathsf{L}$. The two marked sites have identical local
environments, i.e., $P_{R}(j)=P_{R}(k)$ up to radius $R=2$.}
\label{fig:main-schematic}
\end{figure}

We consider an infinite one-dimensional tiling with sites at $\{x_j\}$ and finitely many types of tiles, specified by their lengths $x_j-x_{j-1}>0$ and optional labels. 
The global $U(1)$ symmetry is generated by $\hat{N}=\sum_j\hat{n}_j$, where the local charge on site $j$, $\hat n_j$, is uniformly bounded. The key ingredient to generalizing the LSM theorem to aperiodic systems is the mathematical notion of (weak)
pattern equivariance~\cite{Kellendonk_2017}, which is a natural analogue of translation symmetry. We first recall its definition
for functions on a tiling and then extend it to quantum many-body states. Let $P_R(j)$ denote the patch consisting of $R$ consecutive tiles on each side of site $j$. We write $P_R(j)=P_R(k)$ when the two patches coincide, as illustrated in FIG.~\ref{fig:main-schematic}. 
Let $f$ be a function on the sites of the tiling.
We call $f$ \emph{pattern equivariant}
(PE) if there exists a finite $R$ such that
\[
P_R(j)=P_R(k)\Longrightarrow f(j)=f(k).
\]
We call $f$ WPE if a sufficiently
large patch determines its value to any desired accuracy. More precisely,
for every $\epsilon>0$ there is a finite $R$ such that, for all $j,k$,
\[
P_R(j)=P_R(k)\Longrightarrow d(f(j),f(k))<\epsilon,
\]
where $d$ denotes the distance between function values.

We now extend the notion of WPE to quantum states. We call a state WPE if the reduced density matrix as a function of its central position, $j\mapsto \rho_{[j-L,j+L]}$, is WPE, where local Hilbert spaces are naturally identified. We will only use its direct consequence that the joint probability distribution of local charges is WPE, i.e., $\forall \epsilon>0$ and $L\in\mathbb{N}$, $\exists R\in\mathbb{N}$ such that if $P_R(j)=P_R(k)$, the joint probability distribution $p_{i,L}(n_{-L},...,n_L) = \langle \prod_{r=-L}^{L}\delta_{\hat n_{i+r},n_r}\rangle_{\omega}$ satisfies
\[
|p_{j,L}(n_{-L},...,n_L) - p_{k,L}(n_{-L},...,n_L)|<\epsilon.
\]
Accordingly, the expectation value $\langle F(\hat n_{j-L},...,\hat n_{j+L})\rangle_\omega$ is WPE given any fixed $F$ as a function of local charges.

\emph{Tiling LSM theorem.--} Now we present the LSM theorem to encompass both periodic and aperiodic tilings:
\begin{theorem}\label{thm:tiling-lsm}
If a \(U(1)\)-symmetric Hamiltonian with uniformly bounded finite-range interactions has a WPE, locally unique gapped ground state \(\omega\), then \(\forall \epsilon>0\), \mbox{\(\exists R\in\mathbb{N}\)} such that for $j<k$,
\begin{equation}\label{eq:interval-filling}
\boxed{
P_R(j)=P_R(k)\Rightarrow
\operatorname{dist}\!\left(
  \sum_{i=j}^{k-1}\langle\hat n_i\rangle_{\omega},\,\mathbb Z
\right)<\epsilon .}
\end{equation}
\end{theorem}

Here $\operatorname{dist}(\cdot,\mathbb Z)$ is the distance to the closest integer. In particular, when \(T\) is a periodic tiling with period $x_{j+p}-x_j$, \(P_R(j) =P_R(j+p)\) for all $R\in\mathbb{N}$. We thus recover the $U(1)$ LSM theorem for systems with translation symmetry.

\begin{proof}
Consider the local twist~\cite{Tasaki_2018} defined as
\[
\hat U_{j,\ell}=\exp\!\left[-i
  \sum_{x_j\le x_i<x_j+\ell}\phi_{j,\ell}(x_i)\hat n_i\right],
\]
where $\phi_{j,\ell}(x)$ rises linearly from $0$ to $2\pi$ on
$[x_j,x_j+\ell]$ and remains constant on either side. 
The key identity relating two local twists and the interval charge in between is  
\begin{equation}\label{eq:aperiodic-twist-shift}
\begin{aligned}
\hat U_{k,\ell}&=e^{2\pi i\hat D_{j,k}}\hat U_{j,\ell},\\
\hat D_{j,k}&=\hat{Q}_{j,k}+\hat{q}_{k,\ell}-\hat{q}_{j,\ell},
\end{aligned}
\end{equation}
where $\hat{Q}_{j,k}\equiv\sum_{i=j}^{k-1}\hat{n}_i$ is the interval charge operator between $j$ and $k$, and $\hat{q}_{k,\ell}\equiv \sum_{x_k\le x_i< x_k+\ell}\left(1-\frac{x_i-x_k}{\ell} \right)\hat{n}_i$ is a local operator. For large $\ell$, the gap suppresses fluctuations of $\hat{U}_{k,\ell}$ 
and $\hat{D}_{j,k}$ in $\omega$ and we will show that $e^{2\pi i\langle\hat D_{j,k}\rangle_\omega}
\simeq \langle\hat U_{k,\ell}\rangle_\omega/
                {\langle\hat U_{j,\ell}\rangle_\omega}$. In addition,
for sufficiently large matching patches, WPE ensures that the ratio is
close to one, so $\langle\hat D_{j,k}\rangle_\omega$ is close to an integer.
WPE also implies $\langle\hat q_{j,\ell}\rangle_\omega\simeq\langle\hat q_{k,\ell}\rangle_\omega$,
so $\langle\hat Q_{j,k}\rangle_\omega$ is close to the same integer.

To make this argument precise, we use the following inequalities
\begin{align}
\gamma\bigl(1-|\langle\hat U_{j,\ell}\rangle_\omega|^2\bigr)
&\le \langle\hat U_{j,\ell}^\dagger[\hat H,\hat U_{j,\ell}]\rangle_\omega
\le \frac{C}{\ell},\label{eq:Ubound}\\
\gamma(\langle\hat D_{j,k}^2\rangle_{\omega}-\langle\hat D_{j,k}\rangle_{\omega}^2)
&\le \langle\hat D_{j,k}[\hat H,\hat D_{j,k}]\rangle_\omega
\le \frac{C'}{\ell}.\label{eq:Dbound}
\end{align}
The first inequality in each row follows from the gap inequality Eq.~\eqref{eq:ground-state-gap}.
The second inequalities are energy estimates using the fact that the interactions are uniformly bounded and finite-range, and the details are given in the Supplemental Material (SM) \cite{SupplementalMaterial}.

By the Cauchy--Schwarz inequality and Eq.~\eqref{eq:Dbound},
\begin{equation}\label{eq:twist-phase-error}
\begin{aligned}
&\bigl|\langle\hat U_{k,\ell}\rangle_\omega
 -e^{2\pi i\langle\hat D_{j,k}\rangle_\omega}
  \langle\hat U_{j,\ell}\rangle_\omega\bigr|\\
\le &2\pi\sqrt{\langle\hat D_{j,k}^2\rangle_{\omega}-\langle\hat D_{j,k}\rangle_{\omega}^2}\le 2\pi\sqrt{\frac{C'}{\gamma\ell}}.
\end{aligned}
\end{equation}
Using the triangle inequality,
\begin{equation}\label{eq:triang}
\begin{split}
&|\langle\hat U_{j,\ell}\rangle_\omega|\cdot|1-e^{2\pi i\langle\hat D_{j,k}\rangle_\omega}|\\
\le &\bigl|\langle\hat U_{j,\ell}\rangle_{\omega} - \langle\hat U_{k,\ell}\rangle_\omega\bigr|+\bigl|\langle\hat U_{k,\ell}\rangle_\omega
 -e^{2\pi i\langle\hat D_{j,k}\rangle_\omega}
  \langle\hat U_{j,\ell}\rangle_\omega\bigr|\\
\le &|\langle\hat U_{j,\ell}\rangle_\omega-\langle\hat U_{k,\ell}\rangle_\omega|+2\pi\sqrt{\frac{C'}{\gamma\ell}}.
\end{split}
\end{equation}
From Eq.~\eqref{eq:Ubound}, we can choose a large enough $\ell$ so that $|\langle\hat U_{j,\ell}\rangle_\omega|\ge 1/2$. Using $4\operatorname{dist}(t,\mathbb Z)\le
|e^{2\pi i t}-1|$, we obtain
\begin{equation}
  \begin{split}
&\operatorname{dist}(\langle\hat D_{j,k}\rangle_\omega,\mathbb{Z})\\
\le &\frac{1}{2}|\langle\hat U_{j,\ell}\rangle_\omega-\langle\hat U_{k,\ell}\rangle_\omega|+\pi\sqrt{\frac{C'}{\gamma\ell}}.
  \end{split}
\end{equation}
Furthermore, from $\hat D_{j,k}=\hat{Q}_{j,k}+\hat{q}_{k,\ell}-\hat{q}_{j,\ell}$, we have
\begin{equation}
  \begin{split}
&\operatorname{dist}(\langle\hat Q_{j,k}\rangle_\omega,\mathbb{Z})\\
\le &\frac{1}{2}|\langle\hat U_{j,\ell}\rangle_\omega-\langle\hat U_{k,\ell}\rangle_\omega|\\
&+|\langle\hat q_{j,\ell}\rangle_\omega-\langle\hat q_{k,\ell}\rangle_\omega|+\pi\sqrt{\frac{C'}{\gamma\ell}}.
  \end{split}
\end{equation}
We may first increase $\ell$ so that the last term is less than $\epsilon/2$. Then, by WPE, we may increase the matching patch radius $R$ so that the sum of the first two terms is less than $\epsilon/2$. This completes the proof.
\end{proof}

Recent work has also generalized the LSM theorem to spin chains with two-spin interaction strength $J_r$ decaying faster than \(1/r^2\)~\cite{Hakobyan_2003,ma2024liebschultzmattistheoremlongrangeinteractions,zhou2024validityliebschultzmattistheoremlongrange,Liu_2025}. In the proof of Theorem~\ref{thm:tiling-lsm}, only Eq.~\eqref{eq:Ubound} and Eq.~\eqref{eq:Dbound} depend on the form of interactions. Accordingly, through the following inequalities in SM~\cite{SupplementalMaterial},
\begin{align}\label{eq:long-range-bounds}
\gamma\bigl(1-|\langle\hat U_{j,\ell}\rangle_\omega|^2\bigr)
&\le \langle\hat U_{j,\ell}^\dagger[\hat H,\hat U_{j,\ell}]\rangle_\omega
\le \tilde C\eta_{\ell},\\
\gamma(\langle\hat D_{j,k}^2\rangle_{\omega}-\langle\hat D_{j,k}\rangle_{\omega}^2)
&\le \langle\hat D_{j,k}[\hat H,\hat D_{j,k}]\rangle_\omega
\le \tilde C'\eta_{\ell},\label{eq:long-range-Dbound}
\end{align}
where $\lim_{\ell\rightarrow+\infty}\eta_{\ell}=0$, we prove the following theorem:

\begin{theorem}\label{thm:long-range}
Under the same symmetry and ground-state assumptions, the conclusion of
Theorem~\ref{thm:tiling-lsm} holds for
$\hat H=\sum_{r\ge0}\sum_i\hat h_{i,i+r}$ if each term is supported
on the union of fixed-radius neighborhoods of $i$ and $i+r$ and
$\|\hat h_{i,i+r}\|\le J_r$ with $J_0<\infty$ and
$\sum_{r\ge1}rJ_r<\infty$. This includes power-law interactions with
$J_r=O(r^{-\alpha})$ for $\alpha>2$.
\end{theorem}

\noindent A few remarks are in order:
(1) Since \(\hat n_i\) commutes with both \(\hat U_{j,\ell}\) and \(\hat D_{j,k}\), Eqs.~\eqref{eq:long-range-bounds} and~\eqref{eq:long-range-Dbound} are still valid with additional density-density interactions. Hence, the theorem can be generalized to cases when such interactions are present. (2) The occurrence of a locally unique gapped WPE ground state is generic for realistic models, which provides our theory with predictive power over the phenomenon of \emph{asymptotic quantization of charge expectation values} between recurrent patterns. 

\begin{figure}
  \centering
  \includegraphics[width=\linewidth]{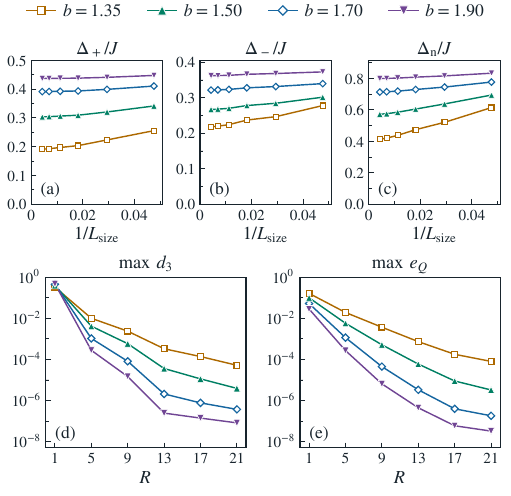}
  \caption{Robustness of charge quantization in open Fibonacci XY
chains. The charge expectation value between sites with matching patches approaches an integer as the matching radius $R$ increases. This behavior
persists across all four values of $b$ studied, showing that
no fine-tuning of the exchange couplings is required.
(a--c). Particle-addition ($\Delta_{+}$), particle-removal ($\Delta_-$), and neutral
excitation ($\Delta_{\texttt{n}}$) gaps versus inverse system size $1/L_{\mathrm{size}}$.
(d, e). Maximum trace distance (max $d_3$) between three-site reduced
states and maximum deviation (max $e_Q$) of the expectation value of interval charge from the nearest integer, over all matching pairs of radius $R$.}
  \label{fig:fibonacci-xy}
\end{figure}

As an illustrative example, we consider a long-range spin-$1/2$ XY model with a magnetic field in the $z$ direction on a Fibonacci tiling, which can be realized in Rydberg atom platforms, 
\begin{equation}
\hat H=-J\sum_{i<j}
\frac{\hat S_i^+\hat S_j^- + \hat S_i^- \hat S_j^+}{|x_i-x_j|^3}
+h_z\sum_i\hat n_i,
\end{equation}
where $\hat n_i=\hat S_i^z+1/2$. We set $J=1, h_z=\frac{1}{2},$ and the lengths of the long and short tiles to be $b$ and $1$, respectively. The expectation value of interval charge approaches an integer [Fig.~\ref{fig:fibonacci-xy}~(e)], as predicted by our theorem. Numeric calculations on chains of up to 233 sites support both underlying assumptions, a finite gap [Fig.~\ref{fig:fibonacci-xy}~(a--c)] and WPE [Fig.~\ref{fig:fibonacci-xy}~(d)].

\emph{Average density and patch frequency.--}\label{average-density-and-patch-frequency}
The LSM theorem gives a constraint on charge-filling in systems with translation symmetry. In aperiodic systems, while for free fermions the gap-labeling theorem governs the average density \cite{BELLISSARD_1992,bellissard2001spacestilingsfinitetelescopic}, the following corollary extends it to the interacting case. 

\begin{corollary}\label{cor:patch-frequency}
If the symmetry and ground-state assumptions of Theorem~\ref{thm:tiling-lsm} hold, $\exists R_1\in\mathbb{N}$ so that the average filling density is
\begin{equation}\label{eq:patch-frequency-density}
\begin{aligned}
\rho &\equiv \lim_{L\to+\infty}\frac{1}{L}
  \sum_{-L/2\le x_j < L/2}\langle\hat n_j\rangle_{\omega}\\
&=\sum_{T_{R_1}} \operatorname{freq}(T_{R_1})\,n(T_{R_1}),
\end{aligned}
\end{equation}
where $\{T_{R_1}\}$ is the set of patches with radius $R_1$, $n(T_{R_1})\in\mathbb{Z}$, and the patch frequency $\operatorname{freq}(T_{R_1})$ is defined as
\[
\operatorname{freq}(T_{R_1})
\equiv \lim_{L\to+\infty}\frac{1}{L}\,
  \#\left\{j\,\middle|\,
    \begin{gathered}
      x_j\in [-L/2,L/2),\\
      P_{R_1}(j) = T_{R_1}
    \end{gathered}
  \right\},
\]
\end{corollary}
\noindent provided that the limits exist.
\begin{proof}
Corollary~\ref{cor:patch-frequency} follows from an equality:
\begin{equation}\label{eq:polarize}
\langle\hat n_j\rangle_\omega= u_{(j-1,j)} -u_{(j,j+1)}+ n_j,
\end{equation}
where $j\mapsto u_{(j-1,j)}\in\mathbb{R}$ is WPE and uniformly bounded, and $j\mapsto n_j\in\mathbb{Z}$ is PE. Since the $u$ terms only contribute to $\rho$ through boundary terms, which vanish in the $L\rightarrow +\infty$ limit, Eq.~\eqref{eq:patch-frequency-density} follows by grouping the \(n_j\) with the same patch type.

We prove Eq.~\eqref{eq:polarize} by introducing a $U(1)$ phase $g_{(j-1,j)}$ on each tile defined through
\begin{equation}\label{eq:def_g}
g_{(0,1)}=1,\quad g_{(j,j+1)} = e^{-2\pi i \langle\hat n_j\rangle_{\omega}} g_{(j-1,j)}.
\end{equation}
Theorem~\ref{thm:tiling-lsm} indicates  that \(j\mapsto g_{(j-1,j)}\) is a WPE function and \(\exists R_0\in\mathbb{N}\) such that
\begin{equation}\label{eq:g_WPE}
P_{R_0}(j) = P_{R_0}(k)
\Rightarrow \bigl|g_{(j-1,j)}-g_{(k-1,k)}\bigr|<1.
\end{equation}
We now construct a WPE function, $j\mapsto u_{(j-1,j)}$, satisfying $e^{2\pi i u_{(j-1,j)}}=g_{(j-1,j)}$. Eq.~\eqref{eq:g_WPE} indicates that, given any fixed $T_{R_0}$, \(g_{(j-1,j)}\) stays on a finite arc of the unit circle on the complex plane so long as $P_{R_0}(j)=T_{R_0}$. Therefore, we choose $u_{(j-1,j)}$ based on the patch-type of $P_{R_0}(j)$ such that 
\begin{equation}
\begin{split}
  &P_{R_0}(j) = P_{R_0}(k)\\
  \Rightarrow&|u_{(j-1,j)}-u_{(k-1,k)}|\le 2|g_{(j-1,j)}-g_{(k-1,k)}|.
\end{split}
\end{equation}
Then WPE of \(g_{(j-1,j)}\) implies WPE of \(u_{(j-1,j)}\). Since there are finitely many different patches with radius \(R_0\), \(|u_{(j-1,j)}|\) is uniformly bounded.
Define $n_j = \langle\hat n_j\rangle_{\omega}-u_{(j-1,j)}+u_{(j,j+1)}$. Eq.~\eqref{eq:def_g} implies that $n_j$ is an integer. Since all terms on the right hand side are WPE, $n_j$ is PE.
\end{proof}
\noindent Note that Ref.~\cite{Else_2021} proposed a topological response theory of quasicrystals, which leads to an LSM-type constraint on the average filling density. We construct an explicit counterexample in SM~\cite{SupplementalMaterial}, where our microscopic theory still applies.

\emph{Spin-\(1/2\) with zero onsite magnetization.--} We apply Theorem~\ref{thm:tiling-lsm} to a simple special case, a spin-1/2 chain on a tiling. Consider a $U(1)$-symmetric Hamiltonian with a WPE ground state satisfying $\langle\hat S^z_j\rangle_{\omega}=0$, such as an $SU(2)$-symmetric state. The global $U(1)$ symmetry is generated by $\hat N = \sum_j \hat n_j=\sum_j(\hat S^z_j+\frac{1}{2})$. Theorem~\ref{thm:tiling-lsm} leads to a geometric obstruction for such a Hamiltonian to be gapped on certain tilings.

Indeed, if the Hamiltonian is gapped, applying Theorem~\ref{thm:tiling-lsm} yields a restriction on the tiling geometry, i.e., the existence of $R$ such that
\begin{equation}\label{eq:even}
P_R(j)=P_R(k)\Longrightarrow k-j \mathrm{\ is\ even}.
\end{equation}
Thus, if condition~\eqref{eq:even} does not hold on the tiling, the Hamiltonian must be gapless. Conversely, if condition~\eqref{eq:even} holds, such a gapped Hamiltonian always exists, e.g.
\begin{equation}\label{eq:dimer-hamiltonian}
\hat H = \sum_{j} \hat{\mathbf{S}}_{2j+1}\cdot \hat{\mathbf{S}}_{2j+2}.
\end{equation}

Let us consider two examples on the Fibonacci tiling and the Thue-Morse tiling. The Fibonacci tiling can be constructed by iterating the substitution $\sigma:\ \mathsf{L}\mapsto \mathsf{LS},\ \mathsf{S}\mapsto \mathsf{L}$ starting from $\mathsf{L}$, where $\mathsf{L}$ and $\mathsf{S}$ represent two types of tiles. The resulting tiling is invariant under this substitution. Since $\sigma^3(\mathsf{L})=\mathsf{LSLLS}$, $\mathsf{LL}$ appears in the tiling. Hence, $\sigma^m(\mathsf{L})\sigma^m(\mathsf{L})$ also appears for arbitrarily large $m$. On the other hand, the lengths of $\sigma^m(\mathsf{L})$ with $m=0,1,2,...$ form a Fibonacci sequence. Therefore, $\forall R\in\mathbb{N}$, we can find $\sigma^m(\mathsf{L})\sigma^m(\mathsf{L})$ where the length of $\sigma^m(\mathsf{L})$ is odd and larger than $2R$. There are two identical patches in each $\sigma^m(\mathsf{L})$ related by an odd translation. This contradicts \eqref{eq:even}, ruling out a WPE, locally unique gapped ground state with zero onsite magnetization.

In contrast, the Thue-Morse tiling satisfies condition \eqref{eq:even} already at $R=3$. It is generated by iterating the substitution rule \(\sigma:\mathsf{L}\mapsto \mathsf{LS},\ \mathsf{S}\mapsto \mathsf{SL}\) starting from $\mathsf{L}$, where $\mathsf{L}$ and $\mathsf{S}$ represent two types of tiles. The tiling can be decomposed into blocks of $\sigma^2(\mathsf{L})=\mathsf{LSSL}$ and $\sigma^2(\mathsf{S})=\mathsf{SLLS}$. The parities of the sites in the center of $\mathsf{LL}$ or $\mathsf{SS}$ are the same. In addition, a tiling patch with radius \(R=3\) always contains $\mathsf{LL}$ or $\mathsf{SS}$, which determines the parity of the central site. Hence, $P_3(j)=P_3(k)\Longrightarrow k-j$ is even. Therefore, the Thue-Morse tiling admits a WPE, locally unique gapped ground state with zero onsite magnetization, realized by the dimer Hamiltonian in Eq.~\eqref{eq:dimer-hamiltonian}.

\emph{Discussion and outlook.--} 
We have established the LSM theorem for interacting one-dimensional systems on aperiodic tilings by introducing  weak pattern equivariance to many-body ground states. Our central finding is the asymptotic quantization of the charge expectation value between sites surrounded by matching patches. This result yields an interacting generalization of the gap-labeling theorem and reveals a geometric obstruction to gapped ground states in spin-\(1/2\) chains with vanishing onsite magnetization. Our work provides a microscopic approach to study quantum phases in aperiodic systems. Since WPE can be defined on higher-dimensional tilings\cite{Kellendonk_2017}, it is natural to consider generalizations of the tilling LSM theorem in higher dimensions, which may deepen our understanding of correlated quantum phases in quasicrystals.

\begin{acknowledgments}
We thank Dan Mao and Liujun Zou for helpful discussions. This work was supported by Beijing Natural Science Foundation (JR26003) and a startup grant from IOP-CAS. We used large language models to assist with mathematical proofs, numerical calculations, and figure preparation. 
\end{acknowledgments}

\nocite{Tasaki_2020,Emperauger_2025,deBruijn_1986,Baake_2013}
\catcode38=13
\def&amp;{\&}
\bibliography{draft}

@article{Lieb_1961, title={Two soluble models of an antiferromagnetic chain}, volume={16}, ISSN={0003-4916}, url={http://dx.doi.org/10.1016/0003-4916(61)90115-4}, DOI={10.1016/0003-4916(61)90115-4}, number={3}, journal={Annals of Physics}, publisher={Elsevier BV}, author={Lieb, Elliott and Schultz, Theodore and Mattis, Daniel}, year={1961}, month=Dec, pages={407–466} }

@article{Chen_2023,
  author = {Chen, Cheng and Bornet, Guillaume and Bintz, Marcus and
            Emperauger, Gabriel and Leclerc, Lucas and Liu, Vincent S. and
            Scholl, Pascal and Barredo, Daniel and Hauschild, Johannes and
            Chatterjee, Shubhayu and Schuler, Michael and
            L{\"a}uchli, Andreas M. and Zaletel, Michael P. and
            Lahaye, Thierry and Yao, Norman Y. and Browaeys, Antoine},
  title = {Continuous symmetry breaking in a two-dimensional {Rydberg} array},
  journal = {Nature},
  volume = {616},
  number = {7958},
  pages = {691--695},
  year = {2023},
  doi = {10.1038/s41586-023-05859-2},
  url = {https://doi.org/10.1038/s41586-023-05859-2}
}

@FOOTNOTE{SupplementalMaterial,
   note = {See Supplemental Material at [URL will be inserted by publisher]
           for the twist and charge-fluctuation bounds, numerical tests
           on a Fibonacci Rydberg chain, and
           a comparison of patch frequencies with the Fourier module.
           The Supplemental Material includes
           Refs.~\cite{Tasaki_2020,Emperauger_2025,deBruijn_1986,Baake_2013,White_1992}.}
}

@article{Oshikawa_1997,
   title={Magnetization Plateaus in Spin Chains: “Haldane Gap” for Half-Integer Spins},
   volume={78},
   ISSN={1079-7114},
   url={http://dx.doi.org/10.1103/PhysRevLett.78.1984},
   DOI={10.1103/physrevlett.78.1984},
   number={10},
   journal={Physical Review Letters},
   publisher={American Physical Society (APS)},
   author={Oshikawa, Masaki and Yamanaka, Masanori and Affleck, Ian},
   year={1997},
   month=Mar, pages={1984–1987} }

@misc{Tasaki_2026,
   author = {Tasaki, Hal},
   title = {The equivalence of topological indices for
            {$\mathrm{U}(1)\rtimes\mathbb{Z}_2$}-symmetric quantum spin chains},
   year = {2026},
   eprint = {2609.34119},
   archivePrefix = {arXiv}
}

@article{Tasaki_2018,
   title={Lieb–Schultz–Mattis Theorem with a Local Twist for General One-Dimensional Quantum Systems},
   volume={170},
   ISSN={1572-9613},
   url={http://dx.doi.org/10.1007/s10955-017-1946-0},
   DOI={10.1007/s10955-017-1946-0},
   number={4},
   journal={Journal of Statistical Physics},
   publisher={Springer Science and Business Media LLC},
   author={Tasaki, Hal},
   year={2018},
   month=Jan, pages={653–671} }

@incollection{tasaki2022liebschultzmattistheoremtopologicalpoint,
      author={Tasaki, Hal},
      title={The {Lieb--Schultz--Mattis} theorem. A topological point of view},
      booktitle={The Physics and Mathematics of {Elliott Lieb}: The 90th Anniversary Volume {II}},
      editor={Frank, Rupert L. and Laptev, Ari and Lewin, Mathieu and Seiringer, Robert},
      publisher={EMS Press},
      year={2022},
      pages={405--446},
      doi={10.4171/90-2/46},
      eprint={2202.06243},
      archivePrefix={arXiv},
      primaryClass={cond-mat.stat-mech},
}

@article{Hakobyan_2003,
   title={The possibility of gapless excitations in antiferromagnetic spin chains with long-range interactions},
   volume={36},
   ISSN={1361-6447},
   url={http://dx.doi.org/10.1088/0305-4470/36/47/L01},
   DOI={10.1088/0305-4470/36/47/l01},
   number={47},
   journal={Journal of Physics A: Mathematical and General},
   publisher={IOP Publishing},
   author={Hakobyan, Tigran},
   year={2003},
   month=Nov, pages={L599–L604} }

@article{ma2024liebschultzmattistheoremlongrangeinteractions,
  title = {Lieb-Schultz-Mattis theorem with long-range interactions},
  author = {Ma, Ruochen},
  journal = {Phys. Rev. B},
  volume = {110},
  issue = {10},
  pages = {104412},
  numpages = {11},
  year = {2024},
  month = {Sep},
  publisher = {American Physical Society},
  doi = {10.1103/PhysRevB.110.104412},
  url = {https://link.aps.org/doi/10.1103/PhysRevB.110.104412}
}

@misc{zhou2024validityliebschultzmattistheoremlongrange,
      title={Validity of the Lieb-Schultz-Mattis Theorem in Long-Range Interacting Systems}, 
      author={Yi-Neng Zhou and Xingyu Li},
      year={2024},
      eprint={2406.08948},
      archivePrefix={arXiv},
      primaryClass={cond-mat.str-el},
      url={https://arxiv.org/abs/2406.08948}, 
}

@article{Liu_2025,
   title={Entanglement area law and Lieb-Schultz-Mattis theorem in long-range interacting systems, and symmetry-enforced long-range entanglement},
   volume={112},
   ISSN={2469-9969},
   url={http://dx.doi.org/10.1103/2jgh-nrj1},
   DOI={10.1103/2jgh-nrj1},
   number={21},
   journal={Physical Review B},
   publisher={American Physical Society (APS)},
   author={Liu, Ruizhi and Yi, Jinmin and Zhou, Shiyu and Zou, Liujun},
   year={2025},
   month=Dec }

@book{Tasaki_2020, title={Physics and Mathematics of Quantum Many-Body Systems}, ISBN={9783030412654}, ISSN={1868-4521}, url={http://dx.doi.org/10.1007/978-3-030-41265-4}, DOI={10.1007/978-3-030-41265-4}, journal={Graduate Texts in Physics}, publisher={Springer International Publishing}, author={Tasaki, Hal}, year={2020} }

@article{BELLISSARD_1992, title={GAP LABELLING THEOREMS FOR ONE DIMENSIONAL DISCRETE SCHRÖDINGER OPERATORS}, volume={04}, ISSN={1793-6659}, url={http://dx.doi.org/10.1142/S0129055X92000029}, DOI={10.1142/s0129055x92000029}, number={01}, journal={Reviews in Mathematical Physics}, publisher={World Scientific Pub Co Pte Lt}, author={BELLISSARD, JEAN and BOVIER, ANTON and GHEZ, JEAN-MICHEL}, year={1992}, month=Mar, pages={1–37} }

@article{bellissard2001spacestilingsfinitetelescopic,
      author={Bellissard, Jean and Benedetti, Riccardo and Gambaudo, Jean-Marc},
      title={Spaces of Tilings, Finite Telescopic Approximations and Gap-Labeling},
      journal={Communications in Mathematical Physics},
      year={2006},
      month=jan,
      date={2006-01-01},
      volume={261},
      number={1},
      pages={1--41},
      issn={1432-0916},
      url={https://doi.org/10.1007/s00220-005-1445-z},
      doi={10.1007/s00220-005-1445-z}
}

@book{Baake_2013, title={Aperiodic Order}, ISBN={9781139025256}, url={http://dx.doi.org/10.1017/CBO9781139025256}, DOI={10.1017/cbo9781139025256}, publisher={Cambridge University Press}, author={Baake, Michael and Grimm, Uwe}, year={2013}, month=Aug }

@article{Else_2021,
   title={Quantum Many-Body Topology of Quasicrystals},
   volume={11},
   ISSN={2160-3308},
   url={http://dx.doi.org/10.1103/PhysRevX.11.041051},
   DOI={10.1103/physrevx.11.041051},
   number={4},
   journal={Physical Review X},
   publisher={American Physical Society (APS)},
   author={Else, Dominic V. and Huang, Sheng-Jie and Prem, Abhinav and Gromov, Andrey},
   year={2021},
   month=Dec }

@article{deBruijn_1986,
   author={de Bruijn, N. G.},
   title={Dualization of multigrids},
   journal={Journal de Physique Colloques},
   volume={47},
   number={C3},
   pages={C3{\textendash}9--C3{\textendash}18},
   year={1986},
   doi={10.1051/jphyscol:1986302}
}

@article{Shechtman_1984,
   author={Shechtman, D. and Blech, I. and Gratias, D. and Cahn, J. W.},
   title={Metallic Phase with Long-Range Orientational Order and No Translational Symmetry},
   journal={Physical Review Letters},
   volume={53},
   number={20},
   pages={1951--1953},
   year={1984},
   doi={10.1103/PhysRevLett.53.1951}
}

@article{Else_2020,
   author={Else, Dominic V. and Thorngren, Ryan},
   title={Topological theory of {Lieb-Schultz-Mattis} theorems in quantum spin systems},
   journal={Physical Review B},
   volume={101},
   number={22},
   pages={224437},
   year={2020},
   doi={10.1103/PhysRevB.101.224437}
}

@article{Kellendonk_2017,
   author={Kellendonk, Johannes and Sadun, Lorenzo},
   title={Conjugacies of model sets},
   journal={Discrete and Continuous Dynamical Systems},
   volume={37},
   number={7},
   pages={3805--3830},
   year={2017},
   doi={10.3934/dcds.2017161}
}

@article{Emperauger_2025,
   author={Emperauger, Gabriel and Qiao, Mu and Chen, Cheng and Caleca, Filippo and Bocini, Saverio and Bintz, Marcus and Bornet, Guillaume and Martin, Romain and G{\'e}ly, Bastien and Klein, Lukas and Barredo, Daniel and Chatterjee, Shubhayu and Yao, Norman Y. and Mezzacapo, Fabio and Lahaye, Thierry and Roscilde, Tommaso and Browaeys, Antoine},
   title={{Tomonaga-Luttinger} Liquid Behavior in a {Rydberg}-Encoded Spin Chain},
   journal={Phys. Rev. X},
   volume={15},
   pages={031021},
   year={2025},
   doi={10.1103/qfnp-6dpz}
}

@article{White_1992,
   author={White, Steven R.},
   title={Density matrix formulation for quantum renormalization groups},
   journal={Phys. Rev. Lett.},
   volume={69},
   pages={2863--2866},
   year={1992},
   doi={10.1103/PhysRevLett.69.2863}
}

@article{Oshikawa_2000,
  author  = {Oshikawa, Masaki},
  title   = {Commensurability, Excitation Gap, and Topology in Quantum
             Many-Particle Systems on a Periodic Lattice},
  journal = {Phys. Rev. Lett.},
  volume  = {84},
  pages   = {1535--1538},
  year    = {2000},
  doi     = {10.1103/PhysRevLett.84.1535}
}

@article{Hastings_2005,
  author  = {Hastings, M. B.},
  title   = {Sufficient conditions for topological order in insulators},
  journal = {Europhys. Lett.},
  volume  = {70},
  pages   = {824--830},
  year    = {2005},
  doi     = {10.1209/epl/i2005-10046-x}
}

@article{Kellendonk_2008,
  author  = {Kellendonk, Johannes},
  title   = {Pattern equivariant functions, deformations and equivalence of tiling spaces},
  journal = {Ergodic Theory Dyn. Syst.},
  volume  = {28},
  pages   = {1153--1176},
  year    = {2008},
  doi     = {10.1017/S014338570700065X}
}

@article{Zaletel_2015,
  author = {Zaletel, Michael P. and Vishwanath, Ashvin},
  title = {Constraints on Topological Order in {Mott} Insulators},
  journal = {Phys. Rev. Lett.},
  volume = {114},
  pages = {077201},
  year = {2015},
  doi = {10.1103/PhysRevLett.114.077201},
  archivePrefix = {arXiv},
  eprint = {1410.2894}
}

@article{Cheng_2016,
  author = {Cheng, Meng and Zaletel, Michael and Barkeshli, Maissam and Vishwanath, Ashvin and Bonderson, Parsa},
  title = {Translational Symmetry and Microscopic Constraints on Symmetry-Enriched Topological Phases: A View from the Surface},
  journal = {Phys. Rev. X},
  volume = {6},
  pages = {041068},
  year = {2016},
  doi = {10.1103/PhysRevX.6.041068},
  archivePrefix = {arXiv},
  eprint = {1511.02263}
}

@article{Ogata_2021,
  author = {Ogata, Yoshiko and Tachikawa, Yuji and Tasaki, Hal},
  title = {General {Lieb--Schultz--Mattis} Type Theorems for Quantum Spin Chains},
  journal = {Commun. Math. Phys.},
  volume = {385},
  pages = {79--99},
  year = {2021},
  doi = {10.1007/s00220-021-04116-9},
  archivePrefix = {arXiv},
  eprint = {2004.06458}
}

@article{Cho_2017,
  title = {Anomaly manifestation of Lieb-Schultz-Mattis theorem and topological phases},
  author = {Cho, Gil Young and Hsieh, Chang-Tse and Ryu, Shinsei},
  journal = {Phys. Rev. B},
  volume = {96},
  issue = {19},
  pages = {195105},
  numpages = {16},
  year = {2017},
  month = {Nov},
  publisher = {American Physical Society},
  doi = {10.1103/PhysRevB.96.195105},
  url = {https://link.aps.org/doi/10.1103/PhysRevB.96.195105}
}
\catcode38=4

\onecolumngrid
\clearpage
\setcounter{secnumdepth}{1}
\setcounter{section}{0}
\setcounter{equation}{0}
\setcounter{figure}{0}
\setcounter{table}{0}
\renewcommand{\thesection}{S\arabic{section}}
\renewcommand{\theequation}{S\arabic{equation}}
\renewcommand{\thefigure}{S\arabic{figure}}
\renewcommand{\thetable}{S\arabic{table}}

\renewcommand{\theHsection}{sm.\arabic{section}}
\renewcommand{\theHequation}{sm.\arabic{equation}}
\renewcommand{\theHfigure}{sm.\arabic{figure}}
\renewcommand{\theHtable}{sm.\arabic{table}}
\pdfbookmark[0]{Supplemental Material}{sm}
\begin{center}
  {\large\bfseries Supplemental Material for\par}
  \vspace{4pt}
  {\large\bfseries Generalized Lieb-Schultz-Mattis theorem in one-dimensional aperiodic systems\par}
\end{center}

\section{Derivation of Eqs.~(4), (5), (\ref{eq:long-range-bounds}), and (\ref{eq:long-range-Dbound})}\label{sm:bounds}
In this section we derive Eqs.~\eqref{eq:long-range-bounds} and~\eqref{eq:long-range-Dbound} for $U(1)$-symmetric Hamiltonians of the following form:
\[
\hat H=\sum_{r\geq 0}\sum_{i\in\mathbb Z}\hat h_{i,i+r},
\]
where $\hat h_{i,i+r}$ is supported on sites
$X_{i,i+r}=[i-s,i+s]\cup[i+r-s,i+r+s]$ with $s\in\mathbb{N}$. The interaction strengths have the following restriction:
\[
\|\hat h_{i,i+r}\|\leq J_r,
\qquad
\sum_{r\ge 1}rJ_r<\infty.
\]
This includes power-law decay $J_r \propto r^{-\alpha}$ with $\alpha>2$ for $r\ge 1$. After averaging over $U(1)$ rotations, each $\hat h_{i,i+r}$ can be chosen to be $U(1)$-symmetric. 
More precisely, let $\hat N_X=\sum_{m\in X}\hat n_m$.
We replace each interaction term by its average over a common rotation
of all sites in $X_{i,i+r}$,
\[
\bar h_{i,i+r}=\frac{1}{2\pi}\int_0^{2\pi}
e^{i\theta\hat N_X}\hat h_{i,i+r}e^{-i\theta\hat N_X}\,d\theta .
\]
Since $\hat H$ is invariant under global $U(1)$ rotations, averaging
term by term leaves $\hat H$ unchanged. Each $\bar h_{i,i+r}$ is
supported on $X_{i,i+r}$ and satisfies $\|\bar h_{i,i+r}\|\leq\|\hat h_{i,i+r}\|\leq J_r$.
We therefore assume $[\hat h_{i,i+r},\hat N_X]=0$ without loss
of generality.

Note that the first inequality in each of Eqs.~\eqref{eq:long-range-bounds} and~\eqref{eq:long-range-Dbound} can be derived following Eq.~\eqref{eq:ground-state-gap} by taking $\hat{V}=\hat{U}_{j,\ell}-\langle\hat{U}_{j,\ell}\rangle_\omega$ and $\hat{V}=\hat{D}_{j,k}-\langle\hat{D}_{j,k}\rangle_\omega$, respectively. We just need to prove the following inequalities:
\begin{align}
  &\langle\hat U_{j,\ell}^\dagger [\hat H, \hat U_{j,\ell}]\rangle_\omega\le \tilde{C}\eta_{\ell},\label{eq:Ubound2}\\
  &\langle\hat D_{j,k}[\hat H,\hat D_{j,k}]\rangle_\omega\le \tilde{C}'\eta_{\ell}\label{eq:Dbound2},
\end{align}
with $\eta_\ell$ satisfying $\lim_{\ell\rightarrow+\infty}\eta_{\ell}=0$. In the special case where $\hat H$ has uniformly bounded finite-range interactions, i.e., $J_r=0$ for $r\ge 1$, Eq.~\eqref{eq:Ubound2} and Eq.~\eqref{eq:Dbound2} reduce to Eq.~\eqref{eq:Ubound} and Eq.~\eqref{eq:Dbound} used in the proof of Theorem~\ref{thm:tiling-lsm}.

\subsection{S1.A Derivation of Eq.~\eqref{eq:Ubound2}}  Note that $\langle\hat U_{j,\ell} [\hat H,\hat U_{j,\ell}^\dagger]\rangle_\omega$ and $\langle\hat U_{j,\ell}^\dagger [\hat H,\hat U_{j,\ell}]\rangle_\omega$ are nonnegative,

\begin{equation}\label{eq:hermitianized}
\langle\hat U_{j,\ell}^\dagger [\hat H,\hat U_{j,\ell}]\rangle_\omega\le \langle\hat U_{j,\ell}^\dagger\hat H \hat U_{j,\ell}+\hat U_{j,\ell}\hat H \hat U_{j,\ell}^\dagger-2\hat H\rangle_\omega.
\end{equation}

For each interaction $\hat{h}_{i,i+r}$, define $\hat f_X(t) = e^{-it\hat Q_X} \hat{h}_{i,i+r} e^{it\hat Q_X}$, where $\hat Q_X = \sum_{m\in X_{i,i+r}} \phi_{j,\ell}(x_m)\hat n_m$. Then the right hand side of Eq.~\eqref{eq:hermitianized} can be rewritten as $\sum_X\langle\hat f_X(1)+\hat f_X(-1)-2\hat f_X(0)\rangle_\omega$, which is bounded by $\sum_X\|\hat f_X(1)+\hat f_X(-1)-2\hat f_X(0)\|$. Using the equality
\[
\hat f_X(1) = \hat f_X(0)+\hat f'_X(0) + \int_0^1 (1-t)\hat f_X''(t)dt,
\] 
the zeroth and first-order terms in $\hat f_X(1)+\hat f_X(-1)-2\hat f_X(0)$ cancel. So we have
\begin{equation}\label{eq:Taylor_int}
  \begin{split}
 \langle\hat U_{j,\ell}^\dagger[\hat H,\hat U_{j,\ell}]\rangle_\omega&\le \sum_X\|\hat f_X(1)+\hat f_X(-1)-2\hat f_X(0)\|\\
  &=\sum_{r\geq0}\sum_{i\in\mathbb{Z}} \Bigl\|\int_0^1(1-t)(e^{-it\hat Q_X}[\hat Q_X,[\hat Q_X,\hat{h}_{i,i+r}]]e^{it\hat Q_X}+e^{it\hat Q_X}[\hat Q_X,[\hat Q_X,\hat{h}_{i,i+r}]]e^{-it\hat Q_X})dt\Bigr\|\\
  &\le\sum_{r\geq 0}\sum_{i\in\mathbb Z}\|[\hat Q_X,[\hat Q_X,\hat h_{i,i+r}]]\|.
  \end{split}
\end{equation}
Since $\hat h_{i,i+r}$ is supported on $X_{i,i+r}$ and $U(1)$-symmetric, $[\hat Q_X,[\hat Q_X,\hat h_{i,i+r}]]=[\hat Q_X',[\hat Q_X',\hat h_{i,i+r}]]$, where $\hat Q_X' = \sum_{k\in X_{i,i+r}}[\phi_{j,\ell}(x_k)-\phi_{j,\ell}(x_{i-s})]\hat n_k$, satisfying
\[
\|\hat Q_X'\|\le  (4s+2)[\phi_{j,\ell}(x_{i+r+s})-\phi_{j,\ell}(x_{i-s})]\sup_k \|\hat n_k\|.
\]
Thus,
\begin{equation}
\|[\hat Q_X,[\hat Q_X,\hat h_{i,i+r}]]\|\le 4\|\hat Q_X'\|^2\|\hat h_{i,i+r}\|\le C_1[\phi_{j,\ell}(x_{i+r+s})-\phi_{j,\ell}(x_{i-s})]^2 J_r.
\end{equation}
Substituting into Eq.~\eqref{eq:Taylor_int} and using $\phi_{j,\ell}(x_{i+r+s})-\phi_{j,\ell}(x_{i-s})\le \min\{2\pi\frac{x_{i+r+s}-x_{i-s}}{\ell},2\pi\}$, we have

\begin{equation}\label{eq:eta_estimate}
  \begin{split}
  \langle\hat U_{j,\ell}^\dagger[\hat H,\hat U_{j,\ell}]\rangle_\omega&\le C_1\sum_{r\ge 0}J_r\sum_{i\in\mathbb{Z}}[\phi_{j,\ell}(x_{i+r+s})-\phi_{j,\ell}(x_{i-s})]^2\\
  &\le C_1\sum_{r\ge 0}J_r \sum_{i\in\mathbb{Z}}\min\{2\pi\frac{x_{i+r+s}-x_{i-s}}{\ell},2\pi\}[\phi_{j,\ell}(x_{i+r+s})-\phi_{j,\ell}(x_{i-s})]\\
  &\le C_1\sum_{r\ge 0} J_r C_2\min\{\frac{r+2s}{\ell},1\}2\pi(r+2s)\le \tilde C\eta_{\ell},
  \end{split}
\end{equation}
where 
\begin{equation}
\eta_\ell = \sum_{r\ge 0}  J_r\min\{\frac{r+2s}{\ell},1\} (r+2s)\le \sum_{r=0}^{r_0}J_r\min\{\frac{r+2s}{\ell},1\} (r+2s)+\sum_{r=r_0+1}^{+\infty}(r+2s)J_r.
\end{equation}
A related charge-fluctuation estimate was obtained in Ref.~\cite{Tasaki_2026}. $\forall \epsilon>0$, the second term of the right hand side is less than $\frac{\epsilon}{2}$ for sufficiently large $r_0$, since $J_r\ge 0$ and $\sum_{r=1}^{+\infty}rJ_r<+\infty$. After fixing $r_0$, the first term of the right hand side is less than $\frac{\epsilon}{2}$ by choosing sufficiently large $\ell$. Thus, $\lim_{\ell\rightarrow +\infty}\eta_{\ell}=0$, proving Eq.~\eqref{eq:Ubound2}. In the special case where $J_r=0$ for $r\ge 1$, $\eta_{\ell} = J_0\min\{\frac{2s}{\ell},1\}2s$, and Eq.~\eqref{eq:Ubound2} reduces to the second inequality in Eq.~\eqref{eq:Ubound}.

\subsection{S1.B Derivation of Eq.~\eqref{eq:Dbound2}} The stationary property $\langle[\hat H,\hat D^2_{j,k}]\rangle_\omega=0$ indicates
\begin{equation}
\langle\hat D_{j,k}[\hat H,\hat D_{j,k}]\rangle_\omega=\frac{1}{2}\langle[\hat D_{j,k},[\hat H,\hat D_{j,k}]]\rangle_\omega=\frac{1}{2}\sum_{r\ge 0}\sum_{i\in\mathbb{Z}}\langle[\hat D_{j,k},[\hat h_{i,i+r},\hat D_{j,k}]]\rangle_\omega\le \frac{1}{2}\sum_{r\ge 0}\sum_{i\in\mathbb{Z}}\|[\hat D_{j,k},[\hat h_{i,i+r},\hat D_{j,k}]]\|.
\end{equation}
Again, since $\hat h_{i,i+r}$ is supported on $X_{i,i+r}$ and $U(1)$-symmetric, $[\hat D_{j,k},[\hat h_{i,i+r},\hat D_{j,k}]] = [\hat D'_{j,k},[\hat h_{i,i+r},\hat D'_{j,k}]]$, where 
$$\hat D'_{j,k} = \frac{1}{2\pi} \sum_{m\in X_{i,i+r}}[\phi_{j,\ell}(x_m)- \phi_{j,\ell}(x_{i-s}) -\phi_{k,\ell}(x_m)+\phi_{k,\ell}(x_{i+r+s})]\hat n_{m},$$
satisfying
\[
\|\hat D'_{j,k}\|\le \frac{(4s+2)}{2\pi}[\phi_{j,\ell}(x_{i+r+s})- \phi_{j,\ell}(x_{i-s})-\phi_{k,\ell}(x_{i-s})+\phi_{k,\ell}(x_{i+r+s})]\sup_m \|\hat n_m\|.
\]
Thus,
\begin{equation}
\begin{split}
  \|[\hat D_{j,k},[\hat h_{i,i+r},\hat D_{j,k}]]\|&\le 4\|\hat D'_{j,k}\|^2\|\hat h_{i,i+r}\|\\
  &\le C_0' [\phi_{j,\ell}(x_{i+r+s})- \phi_{j,\ell}(x_{i-s})-\phi_{k,\ell}(x_{i-s})+\phi_{k,\ell}(x_{i+r+s})]^2J_r\\
  &\le C_1'\{[\phi_{j,\ell}(x_{i+r+s})- \phi_{j,\ell}(x_{i-s})]^2+[\phi_{k,\ell}(x_{i+r+s})-\phi_{k,\ell}(x_{i-s})]^2\}J_r.
\end{split}
\end{equation}
We have used $\{[\phi_{j,\ell}(x_{i+r+s})- \phi_{j,\ell}(x_{i-s})]-[\phi_{k,\ell}(x_{i+r+s})-\phi_{k,\ell}(x_{i-s})]\}^2\ge 0$. Then, following the same method as Eq.~\eqref{eq:eta_estimate}, we have
\begin{equation}
  \langle\hat D_{j,k}[\hat H,\hat D_{j,k}]\rangle_\omega\le C_1' \sum_{r\ge 0}J_r\sum_{i\in\mathbb{Z}}\{[\phi_{j,\ell}(x_{i+r+s})- \phi_{j,\ell}(x_{i-s})]^2+[\phi_{k,\ell}(x_{i+r+s})-\phi_{k,\ell}(x_{i-s})]^2\}\le \tilde{C}'\eta_{\ell},
\end{equation}
with the same $\eta_{\ell}$. When $J_r=0$ for $r\ge 1$, the above equation reduces to the second inequality in Eq.~\eqref{eq:Dbound}.

\section{Numerical details}
\label{app:rydberg}

The Fibonacci XY chain discussed in the main text can be realized in Rydberg atom systems, where the spin states
$\uparrow$ and $\downarrow$ can be encoded in the $70S_{1/2}$ ($m_J=1/2$)
and $70P_{1/2}$ ($m_J=-1/2$) levels of $^{87}\mathrm{Rb}$,
respectively~\cite{Emperauger_2025}. To reduce boundary effects, we choose open
segments that preserve all short bonds, which carry the strongest exchange couplings.
We use the two-site density matrix renormalization group (DMRG)~\cite{White_1992}
in sectors of fixed total $U(1)$ charge $N$, retaining all pairwise
exchange couplings. Let $N_0$ denote the number of short tiles in the segment. For all
values of $b$ and chains of 34, 89, and 233 sites, DMRG without a
fixed $N$ yields states with less than $2\times10^{-9}$ of their
weight outside the $N=N_0$ sector. We therefore obtain the ground state
by minimizing the energy in the $N=N_0$ sector.
Let $E_0(N)$ and $E_1(N)$ denote the two lowest energies in sector $N$. We define
the particle-addition, particle-removal, and neutral excitation gaps
[Fig.~\ref{fig:fibonacci-xy}~(a--c)] as
\[
\Delta_{\pm}=E_0(N_0\pm1)-E_0(N_0),\qquad
\Delta_{\texttt{n}}=E_1(N_0)-E_0(N_0).
\]

For each pair of sites $j<k$ with $P_R(j)=P_R(k)$, we compute the trace distance $d_3$ between the three-site reduced states $\rho^\omega_{j,1}$, defined on sites $j-1,j,j+1$, to verify WPE. We then compute the deviation $e_Q$ of the expectation value of charge in $[j,k)$ from the nearest integer,
\begin{align}
d_3(j,k)&=\tfrac12\|\rho^\omega_{j,1}-\rho^\omega_{k,1}\|_1,\\
e_Q(j,k)&=\operatorname{dist}\!\left(
 \langle\hat Q_{j,k}\rangle_\omega,\mathbb Z\right),\qquad
 \hat Q_{j,k}=\sum_{i=j}^{k-1}\hat n_i .
\end{align}
To accommodate patches of radius up to $R=21$ and reduce boundary
effects, we restrict both endpoints to the central 191 sites of the 233-site chain. We find 6246 matching pairs at $R=1$ and 371 at $R=21$. For all four values of $b$, the maxima of $d_3$ and $e_Q$ over matching pairs decrease as $R$ increases, as shown in Fig.~\ref{fig:fibonacci-xy}~(d) and (e).

Increasing the bond dimension $\chi$ from 24 to 30 changes each gap by less than $10^{-3}J$ and both maxima by less than $1.2\%$ for $1\le R\le21$.
The bond dimension thus has little effect on our numerical results over the range tested.

\section{Patch frequency vs Fourier module}\label{sm:fourier-module}
Based on the topological response theory, Ref.~\cite{Else_2021} (Sec.~VII, Eq.~(37)) claimed that the average filling density of the ground state of a one-dimensional SPT with internal $U(1)$ symmetry and quasicrystalline structure can be written as
\begin{equation}\label{eq:fourier-module-density}
  \rho = \frac{1}{2\pi} \sum_{I=1}^D C_I K^I,\qquad C_I\in\mathbb{Z},
\end{equation}
where $\{K^I\}$ are generators of the Fourier module of the quasicrystal. Given the Fourier module, the de Bruijn construction~\cite{deBruijn_1986} produces a tiling with this Fourier module. For such tilings, Eq.~\eqref{eq:fourier-module-density} can be realized by decorating each type of tile with an integer charge, which is a special case of Eq.~\eqref{eq:patch-frequency-density}.

However, even on a de Bruijn tiling, Eq.~\eqref{eq:patch-frequency-density} allows densities that are not allowed by \eqref{eq:fourier-module-density}, which can be realized by a WPE, locally unique gapped ground state of a $U(1)$-symmetric Hamiltonian. The ground state also satisfies the definition of the quasicrystalline structure in Ref.~\cite{Else_2021} (Sec.~IV.A, Eq.~(14)), i.e. the expectation value of any local operator as a function of its position can be expanded by a Fourier series with wavevectors in the Fourier module. The example is as follows.

The tiling in our example is constructed by the standard cut-and-project procedure. Define
\[
\vec{n}(x) = \begin{pmatrix}
  \lfloor{\theta_1+r_1 x}\rfloor\\
  \lfloor{\theta_2+r_2 x}\rfloor\\
  \lfloor{\theta_3+r_3 x}\rfloor
\end{pmatrix},
\]
where $x\in\mathbb{R}$, $\vec{r} = \frac{1}{\sqrt{21}}(4,\sqrt{2},\sqrt{3})$, and $\vec{\theta}$ is chosen so that no two components of $\vec{n}(x)$ change simultaneously.

$\vec{n}(x)$ corresponds to a zig-zag line in $\mathbb{R}^3$ which stays within $\vec{\theta}+\mathbb{R}\vec{r} - [0,1)^3$. We obtain a de Bruijn tiling on the straight line by projecting each segment of the zig-zag line to $\vec{\theta}+\mathbb{R}\vec{r}$: whenever $n_i$ increases by \(1\) with respect to $x$, we add a tile of length $r_i$, $i=1,2,3$, corresponding to types \(\mathsf{A}\), \(\mathsf{B}\), \(\mathsf{C}\).

The Fourier module of this tiling is obtained by projecting the reciprocal lattice of the three-dimensional cubic lattice, $2\pi\mathbb{Z}^3$, along the direction $\vec{r}$ \cite{Baake_2013}. It is generated by
\[
K^1 = \frac{8\pi}{\sqrt{21}},\qquad
K^2 = \frac{2\sqrt{2}\pi}{\sqrt{21}},\qquad
K^3 = \frac{2\sqrt{3}\pi}{\sqrt{21}}.
\]
So the densities allowed by Eq.~\eqref{eq:fourier-module-density} are
\[
\frac{4}{\sqrt{21}}\mathbb{Z}+\frac{\sqrt{2}}{\sqrt{21}}\mathbb{Z}+\frac{\sqrt{3}}{\sqrt{21}}\mathbb{Z}.
\]
However, it does not include the patch frequency of \(\mathsf{AA}\) \cite{Baake_2013},
\[
\frac1{\sqrt{21}} \left(4-\sqrt2-\sqrt3+\frac{\sqrt6}{4}\right).
\]
So if we decorate each site in the center of \(\mathsf{AA}\) with charge~\(1\) and all other vertices with charge~\(0\), we obtain a density allowed by \eqref{eq:patch-frequency-density} but not \eqref{eq:fourier-module-density} \cite{Else_2021}. This average density is realized by the ground state of the following $U(1)$-symmetric spin-1/2 Hamiltonian
\[
\hat H = \sum_j t_j \hat S_j^z.
\]
$t_j$ equals \(-1\) if $j$ is in the center of \(\mathsf{AA}\), and \(1\) otherwise. The ground state is a product state $\omega$ with $\langle\hat n_j\rangle_{\omega}=1$ for $j$ in the center of \(\mathsf{AA}\) and $\langle\hat n_j\rangle_{\omega}=0$ otherwise. $\omega$ is obviously a WPE, locally unique and gapped ground state.

For this product state, the expectation value of a local operator, $\langle\hat o(x)\rangle_{\omega}$, only depends on the local tiling pattern, which depends on $\{\vec{\theta}+\vec{r} x\}\in\mathbb{R}^3/\mathbb{Z}^3$. A $\mathbb{Z}^3$-periodic function on $\mathbb{R}^3$ can be expanded by a Fourier series with wavevectors in the reciprocal lattice $2\pi\mathbb{Z}^3$. And its restriction to $\vec{\theta}+\mathbb{R}\vec{r}$ can be expanded by a Fourier series with wavevectors in the Fourier module. So $\omega$ satisfies the definition of the quasicrystalline structure in Ref.~\cite{Else_2021} (Sec.~IV.A, Eq.~(14)). We indeed have a counterexample.

In addition, on a more general quasicrystalline tiling, a natural requirement is that changing the length of one type of tile, with lengths of different types kept different, only changes the allowed densities by a ratio of the average tile-lengths, because the microscopic constraint is not changed. This is satisfied by Eq.~\eqref{eq:patch-frequency-density}, but not Eq.~\eqref{eq:fourier-module-density}.

\end{document}